\documentclass[11pt,a4paper]{article}

\usepackage[T1]{fontenc}
\usepackage[utf8]{inputenc}
\usepackage{lmodern}
\usepackage[margin=1in]{geometry}
\usepackage{amsmath,amssymb,amsthm}
\usepackage{microtype}
\usepackage{xcolor}
\definecolor{linkblue}{RGB}{0,65,130}
\usepackage[
  colorlinks=true,
  linkcolor=linkblue,
  citecolor=linkblue,
  urlcolor=linkblue,
  bookmarksnumbered=true,
  pdftitle={Triangle Counting in Sublinear Settings},
  pdfauthor={Aditya Gupta, Aniket Khan, Atharva Kumbhar, Metul Prabhu},
  pdfsubject={A survey of triangle counting in sublinear settings}
]{hyperref}

\newcommand{\E}{\mathbb E}
\newcommand{\Var}{\operatorname{Var}}
\newcommand{\wt}{\operatorname{wt}}
\newcommand{\Os}{O^{*}}
\newcommand{\ind}{\mathbf 1}

\newcommand{\sourceResult}[2]{\href{https://arxiv.org/pdf/1505.01927\#page=#1}{#2}}
\newsavebox{\algorithmboxcontent}
\newenvironment{algorithmbox}{%
  \par\smallskip\begingroup
  \setlength{\fboxsep}{7pt}%
  \begin{lrbox}{\algorithmboxcontent}%
  \begin{minipage}{\dimexpr\linewidth-2\fboxsep-2\fboxrule\relax}%
  \small\setlength{\parskip}{2pt}%
}{%
  \end{minipage}\end{lrbox}%
  \noindent\fbox{\usebox{\algorithmboxcontent}}%
  \par\endgroup\smallskip
}

\AtBeginDocument{%
  \setlength{\parskip}{3pt}%
  \setlength{\abovedisplayskip}{6pt plus 2pt minus 2pt}%
  \setlength{\belowdisplayskip}{6pt plus 2pt minus 2pt}%
}
\title{Triangle Counting in Sublinear Settings\\[0.35em]
  \large A Survey with an In-Depth Study of Seshadhri's Algorithm}
\author{
    Aditya Gupta\thanks{Equal contribution.} \qquad
    Aniket Khan\footnotemark[1] \qquad
    Atharva Kumbhar\footnotemark[1] \qquad
    Metul Prabhu\footnotemark[1]\\[0.8em]
    \small School of Computing, National University of Singapore
}
\date{\today}
\makeatletter
\renewcommand{\@maketitle}{%
  \newpage\vspace*{-1.5em}
  \begin{center}
    {\LARGE\@title\par}%
    \ifx\@author\@empty\else\vskip1em{\large\@author\par}\fi
    \ifx\@date\@empty\else\vskip0.5em{\@date\par}\fi
  \end{center}\par\vskip0.5em
}
\makeatother

\begin{document}
\maketitle

\begin{abstract}
This survey reviews approximate triangle counting in streaming and oracle settings. We first discuss earlier approaches based on local sampling,
wedge closure, and graph sparsification. We then provide an in-depth
explanation of Seshadhri's sublinear query algorithm, focusing on its construction,
heavy and light vertices, triangle weights, and the sampling procedure used in the absence of
a uniform random-edge oracle. We examine the expectation, variance,
concentration, and cost arguments, identifying steps in the source analysis
that require further justification. Finally, we discuss recent work on
random-walk access, arboricity-based bounds, and adaptation to unknown
arboricity, highlighting directions for future research.
\end{abstract}

\section{Introduction}

Triangle counting is a fundamental task in graph analysis, underpinning measures such as clustering coefficients and transitivity~\cite{SPK13}, with applications in communication networks, social networks, and bioinformatics~\cite{Ses15}. It is a well-studied problem in the
theoretical computer science community, in both streaming and oracle settings.

Exact counting methods include fast matrix multiplication~\cite{AYZ97},
while spectral techniques have also been developed for approximate
counting~\cite{Tso08}. Chiba and Nishizeki~\cite{CN85} and Schank and
Wagner~\cite{SW05} improved exact and practical triangle-counting methods.
Especially in the streaming setting, there was substantial progress:
different sampling and sparsification strategies were proposed to reduce
the memory required~\cite{BFL06,TKMF09,PTTW13}. These algorithms still
read the entire edge stream. In the oracle setting, the challenge was to
estimate the triangle count by querying only a small part of the graph,
and a general multiplicative approximation in sublinear time remained open.
Finally, the seminal work of Eden, Levi, and Ron~\cite{ELR15} gave the first
truly sublinear algorithm in this query model, with complexity depending
on the triangle count. Their algorithm involved many intricate ideas,
so Seshadhri~\cite{Ses15} proposed a simpler algorithm with a substantially
simpler analysis and similar running time, up to polynomial factors in
$\varepsilon^{-1}$ and $\log n$.

In this paper, we provide a brief overview of approaches to triangle
counting, followed by a detailed analysis of Seshadhri's algorithm and
a discussion of current areas of focus.

\section{Earlier Efforts}

\subsection{Local Sampling, Wedges and Triangle Closure}
\label{sec:earlier-local-sampling}

Early approaches to approximate triangle counting focused on reducing the computational cost of processing large graphs through random sampling. Instead of enumerating every triangle, these algorithms sample smaller local structures and use the observed results to estimate the total triangle count. The main challenge is to obtain a representative sample while using significantly fewer computational resources than exact enumeration.

These methods operate under different graph access models. In the streaming model, edges arrive sequentially and only limited information can be stored, whereas the query model provides exact information about selected vertices or edges through degree, neighbor, and edge-existence queries.

\paragraph{Triangle Counting in Data Streams}
One of the earlier contributions to streaming triangle counting was made by Buriol et al.~\cite{BFL06}. The authors proposed randomized algorithms for estimating the number of triangles in an undirected graph presented as a stream of edges. Their first algorithm works with edges arriving in arbitrary order, while the second considers an incidence stream, where all edges incident to a vertex appear consecutively.

The main idea is to sample candidate configurations and determine whether they form triangles. Let $T_i$ denote the set of triples of vertices whose induced subgraph contains exactly $i$ edges. Since a triangle contains three edges, the total number of triangles is $t=|T_3|$.

For the arbitrary-order streaming algorithm, the authors establish a space bound of
\begin{equation*}
O\!\left(\frac{1}{\varepsilon^2}\log\frac{1}{\delta}\left(1+\frac{|T_1|+|T_2|}{t}\right)\right)
\end{equation*}
where $\varepsilon$ is the relative error and $\delta$ is the failure probability. This result improves over sampling uniformly from all possible triples of vertices, since triples containing no edges are excluded from the sampling space. However, the space requirement can still be large when the graph contains relatively few triangles compared with the number of candidate triples.

The authors obtain a stronger result for incidence streams, with space complexity
\begin{equation*}
O\!\left(\frac{\log n}{\varepsilon^2}\log\frac{1}{\delta}\left(1+\frac{|T_2|}{t}\right)\right)
\end{equation*}
This reduces the dependence on candidate configurations by focusing on triples containing two edges. The improvement illustrates how additional information about the order of arriving edges can make sampling more efficient. However, arbitrary graph streams do not necessarily satisfy this ordering assumption. Thus, an important limitation is that the more efficient sampling procedure requires a more structured input stream.

\paragraph{Wedge Sampling}
A related approach was developed by Seshadhri, Pinar, and Kolda~\cite{SPK13}. Rather than sampling general candidate triples, the authors focus on wedges, which are paths of length two. A wedge consists of two edges sharing a common vertex and is called closed when its two remaining endpoints are connected by an edge.

Let $G=(V,E)$ be an undirected graph with $n$ vertices, $m$ edges, and $t$ triangles. If $d_v$ denotes the degree of vertex $v$, the total number of wedges is
$W=\sum_{v\in V}\binom{d_v}{2}$.
Every triangle contains exactly three closed wedges. Therefore, assuming $W>0$, the probability that a uniformly sampled wedge is closed is
$p=\frac{3t}{W}$.
This relationship allows the triangle count to be estimated by measuring the fraction of sampled wedges that are closed. Suppose $s$ wedges are sampled independently and uniformly. Define
\begin{equation*}
X_i=\begin{cases}1,&\text{if the $i$th wedge is closed}\\0,&\text{otherwise}\end{cases}
\end{equation*}
The observed closure probability is
$\widehat p=\frac{1}{s}\sum_{i=1}^{s}X_i$,
giving the triangle-count estimator
$\widehat t=\frac{W}{3}\widehat p$.
Since $\mathbb{E}[X_i]=p$, the estimator is unbiased:
$\mathbb{E}[\widehat t]=\frac{W}{3}p=t$.
With $s\geq(2\varepsilon^2)^{-1}\ln(2/\delta)$ independent wedge samples, $\widehat p$ has additive error at most $\varepsilon$ with probability at least $1-\delta$, independently of the graph size. This gives $|\widehat t-t|\leq\varepsilon W/3$; it does not ensure small relative error in $t$ when triangles are rare. The method also requires uniform wedge sampling and closure checks, which are harder to support in a stream.

\paragraph{Neighborhood Sampling}
Pavan et al.~\cite{PTTW13} addressed the problem of detecting triangles under streaming constraints through a technique called \emph{neighborhood sampling}. Their algorithm samples an edge from the stream and subsequently samples another edge that shares an endpoint with it. These two edges form a candidate wedge, and the algorithm checks whether a later arriving edge completes the triangle.

Unlike uniform wedge sampling on an accessible graph, neighborhood sampling constructs candidate configurations while processing the edge stream. This avoids the need to store the entire graph or revisit previously discarded edges.

The authors provide one-pass algorithms for both triangle counting and uniform triangle sampling. Let $\Delta$ denote the maximum vertex degree, and let
$s(\varepsilon,\delta)=\frac{1}{\varepsilon^2}\log\frac{1}{\delta}$.
Their triangle-counting algorithm has a space bound of
\begin{equation*}
O\!\left(s(\varepsilon,\delta)\frac{m\Delta}{t}\right)
\end{equation*}
while their triangle-sampling algorithm has a space bound of
\begin{equation*}
O\!\left(\frac{m\Delta}{t}\right)
\end{equation*}
They also obtain a sharper counting bound using a graph-dependent parameter called the \emph{tangle coefficient}. Their implementation supports constant amortized processing time per edge through bulk processing.

The worst-case space bound depends on the maximum degree $\Delta$ and triangle count $t$: high-degree vertices or few triangles can require many sampling instances.

\paragraph{Reservoir Sampling and the Birthday Paradox}
Another approach to reducing the memory requirement was introduced by Jha, Seshadhri, and Pinar~\cite{JSP13}. The authors developed a single-pass streaming algorithm based on maintaining samples of edges and wedges.

The approach draws on the birthday paradox to generate wedges from a small sample of edges.

The algorithm maintains an edge reservoir containing a random sample of previously observed edges. As new edges arrive, the sampled edges can form wedges, some of which are maintained in a separate wedge reservoir. When a later edge closes a sampled wedge, the algorithm records the closure and uses these observations to estimate transitivity and the triangle count.

This approach makes better use of the sampled edges because a single stored edge may participate in several candidate wedges. The authors show that, under favorable graph conditions, including constant transitivity and a suitable relationship between the number of edges and wedges, their algorithm requires only
$O(\sqrt n)$
space for accurate estimation.

The progression is from sampling candidate triples in streams~\cite{BFL06} to sampling wedges directly~\cite{SPK13}, constructing them through neighborhood sampling~\cite{PTTW13}, and generating them from edge reservoirs~\cite{JSP13}. These methods reduce the work per candidate, but their accuracy and space requirements still depend on triangle prevalence, graph structure, and the available access model.

\subsection{Graph Sparsification}

\paragraph{Independent Edge Sparsification}
Another interesting line of work is graph sparsification for triangle
counting. Tsourakakis, Kang, Miller, and Faloutsos~\cite{TKMF09} proposed
DOULION, which creates a sparse subgraph by deleting edges and rescales
the resulting triangle count to estimate the count in the original graph.
This approach is particularly useful for large graphs that do not fit
into memory and can also serve as a preprocessing step for streaming
algorithms. It complements existing triangle-counting algorithms by
reducing the size of their input. Since their cost often depends on the
number of edges $m$, sparsification directly targets this quantity.

Given a parameter $0<p\le1$, the algorithm retains each edge of $G$
independently with probability $p$, forming $G'$ with $pm$ edges in
expectation. Run a black-box exact triangle-counting algorithm on $G'$;
if its output is $T$, return $\widehat t=T/p^3$. Let $t$ be the original
triangle count and $\delta_i$ indicate whether triangle $i$ survives.
All three edges must survive, so $\E[\delta_i]=p^3$. Even this simple
edge-deletion scheme therefore gives an unbiased estimator:
\[
  \E[\widehat t]=\frac1{p^3}\sum_{i=1}^{t}\E[\delta_i]
    =\frac{tp^3}{p^3}=t
\]
Its variance is
\[
  \Var(\widehat t)
    =\frac{t(p^3-p^6)+2k(p^5-p^6)}{p^6}
\]
where $k$ is the number of unordered pairs of distinct triangles sharing
an edge. Thus triangle overlap affects the accuracy of the estimate.

The edge-sampling stage is embarrassingly parallel, and the framework can
use parallel triangle counters. The authors demonstrate substantial
speedups experimentally on real and synthetic graphs. Sparsification
still requires scanning the input edges; its benefit is the smaller
retained graph and the reduced subsequent counting cost.

\paragraph{Triangle Sparsifiers and Strong Concentration}
The variance in \cite{TKMF09} reflects that triangle indicators are not
independent: an edge can contribute to multiple triangles. Tsourakakis,
Kolountzakis, and Miller~\cite{TKM11} extend this study by treating the
sampled count as a polynomial of independent edge indicators:
$Y=\sum_{\Delta}\prod_{e\in\Delta}x_e$, where
$x_e=\ind_{\{e\text{ is retained}\}}$ and $\E[Y]=p^3t$.
Expected partial derivatives quantify dependence on individual edges and
groups of edges. The Kim--Vu bound~\cite{KV00} uses this average sensitivity.
For a degree-$d$ polynomial with nonnegative coefficients, define
$Q=\max_{|\alpha|\ge1}\E[\partial^\alpha Y]$, where $|\alpha|$ is the
derivative order. If $\E[Y]\ge Q$ and $\lambda\ge1$, the bound is
\[
  \Pr\!\left[|Y-\E[Y]|\ge
    c_d\lambda^d\sqrt{\E[Y]Q}\right]
  \le \exp\!\left(-\lambda+(d-1)\log m\right)
\]
where $c_d$ depends only on $d$. For triangles, $d=3$ and
$Q=\max\{1,p^2\Delta_{\max}\}$, with $\Delta_{\max}$ the maximum number
of triangles sharing one edge. The resulting guarantee, for fixed
$\gamma,\varepsilon,K>0$ and sufficiently large $n$, is
\[
  \frac{p^3t}{\max\{1,p^2\Delta_{\max}\}}
    \ge(\log n)^{6+\gamma}
  \quad\Longrightarrow\quad
  \Pr[|\widehat t-t|\ge\varepsilon t]\le n^{-K}
  \qquad \widehat t=Y/p^3.
\]
Thus the estimator concentrates around its expectation, equal to the
actual count $t$, under conditions on triangle density, overlap, and the
sampling probability. This strengthens unbiasedness into a high-probability
approximation guarantee.

\paragraph{Degree-based Vertex Partitioning}
Kolountzakis, Miller, Peng, and Tsourakakis~\cite{KMPT10} combine two
approaches: edge sparsification followed by triple sampling. Their method
also admits a three-pass semi-streaming adaptation for a stream organized
by vertex adjacency lists. It combines sparsification with earlier sampling
ideas~\cite{BFL06}, using the degree partition of Alon, Yuster, and
Zwick~\cite{AYZ97} to treat low- and high-degree vertices separately.
This distinction also appears in later sublinear methods.

\begin{enumerate}
\setlength{\itemsep}{2pt}\setlength{\parsep}{0pt}
  \item \textbf{Sparsify.} Retain each edge independently with probability
    $p$. Balancing the costs of sparsification and subsequent sampling
    suggests
    \[
      p_{\mathrm{bal}}=
      \left(\frac{\sqrt m\log n}{t\varepsilon^2}\right)^{2/5}
      \qquad
      p^3=\Omega\!\left(
        \frac{\Delta_{\max}\log n}{t\varepsilon^2}\right)
      \quad\text{for concentration}
    \]
    The chosen probability must respect the concentration requirement and
    $p\le1$; $p=1$ skips sparsification.
  \item \textbf{Construct the candidate pool implicitly.} For the current
    graph with $M$ edges, split vertices at degree $\sqrt M$. For low-degree
    centers, generate candidates from pairs of neighbors; for high-degree
    centers, use vertex--edge pairs. The implicit pool $U$ has size
    $O(M^{3/2})$: the low-degree contribution is bounded by
    $\sum_{d_v\le\sqrt M}d_v^2\le2M^{3/2}$, and there are at most
    $2\sqrt M$ high-degree vertices, each paired with at most $M$ edges.
  \item \textbf{Sample and rescale.} Write $\mathcal S$ for $s$ independent
    uniform draws from $U$. With bookkeeping assigning each triangle a
    unique representative, its acceptance probability is $t'/|U|$, where
    $t'$ counts triangles in the current graph. Taking
    $s=O(|U|\log n/(t'\varepsilon^2))$, multiply the accepted fraction by
    $|U|$ to estimate $t'$, then divide by $p^3$ if sparsification was used.
\end{enumerate}
The paper reports a $(1\pm\varepsilon)$ approximation with high probability
and the following running-time bound, where $\Delta_{\max}$ is the maximum
number of triangles sharing an edge:
\[
  O\!\left(m+
    \frac{m^{3/2}\Delta_{\max}\log n}{t\varepsilon^2}\right)
\]

\section{In-Depth Study: A Simpler Sublinear Algorithm for
Approximating the Triangle Count}
\label{sec:seshadhri}

\subsection{Problem definition}
Let $G=(V,E)$ have $n$ vertices, $m$ edges, and $t$ triangles. The query model supplies a vertex's degree, its $i$th neighbor, and whether two vertices are adjacent. It can supply uniformly random vertices but not edges. Seshadhri's \sourceResult{2}{Theorem 1} states an expected running time of
\[
 \Os\!\left(\frac n{t^{1/3}}+\frac{m^{3/2}}t\right)
\]
for a $(1\pm\varepsilon)$ estimate with constant success probability. Here $\Os$ suppresses factors polynomial in $\varepsilon^{-1}$ and $\log n$.

The starting idea is to sample an edge and estimate its triangle count by sampling neighbors of its lower-degree endpoint and looking for intersections with the other endpoint. Taking more neighbor samples when that endpoint has large degree controls the noise conditional on the edge. To implement sampling without a random-edge oracle, the algorithm first samples vertices and then edges incident to them. The vertices are then classified as heavy or light based on their degree and triangle count. The algorithm only retains triangles with at least one light vertex, and weights them to correct for repeated counting. The final estimate is a scaled average of the sampled triangle weights. This helps avoid the problem of a few heavy vertices dominating the sample.

\subsection{Building the estimator}
As in the paper, $d_v$ is the degree, $\delta(v)$ the set of incident edges, $\Gamma(v)$ the neighborhood, $t_e$ the number of triangles containing $e$, and $T_e$ their set. Define $t_v=\sum_{e\in\delta(v)}t_e$, twice the number of triangles containing $v$. Initially $m,t$ are used to choose sample sizes. The next section discusses how these can be estimated, and relevant bounds for each estimation. We assume $t>0$ (hence $n,m\ge3$) and an adjustable constant $\varepsilon > 0$, round sample sizes up, and round the median repetition count to an odd integer. Logarithms are natural.

\subsubsection{Estimating edge triangle counts}
Fix an edge $e$ and let $u$ be its lower-degree endpoint. A uniform neighbor $w$ of $u$ closes a triangle with probability $t_e/d_u$. In the classifier, the $k$th trial pays $Z_k=d_u$ if a triangle closes and zero otherwise. Thus
\[
 \E[Z_k\mid e]=\frac{t_e}{d_u}d_u=t_e
\]
Averaging $\lceil d_u/\sqrt m\rceil$ independent trials preserves this mean. The sample count grows with the lower endpoint's degree, rather than with a heavy/light label. Under an ideal uniform-edge oracle the mean would be $3t/m$, and scaling by $m/3$ would estimate $t$. The actual algorithm below uses vertex incidences and weights instead.

\subsubsection{Estimating vertex triangle counts and classifying vertices}
The procedure $\mathrm{heavy}(v)$ immediately declares $v$ heavy if $d_v>2m/(\varepsilon t)^{1/3}$ and light if $d_v=0$. Otherwise, it samples $s$ incident edges. For the $j$th edge, $Y_j$ is the average of the preceding neighbor trials. In repetition $i$, set
\[
 X_i=\frac{d_v}{s}\sum_{j=1}^sY_j\qquad
 \E[Y_j]=\frac1{d_v}\sum_{e\in\delta(v)}t_e=\frac{t_v}{d_v}
 \qquad \E[X_i]=t_v
\]
The median of $c\log n$ independent $X_i$ values is compared with $t^{2/3}/\varepsilon^{1/3}$. If the median exceeds this threshold, $v$ is declared heavy, otherwise light. Thus neighbor sampling estimates an edge count, edge sampling estimates a vertex count, and repetition improves the reliability of the label. Fix classifier randomness independently of the main samples and reuse each label, as in the paper. Write $L,H$ for the resulting light and heavy sets. We later discuss the upper bound on $|H|$ and how it affects the final estimate.

\subsubsection{Assigning weights to triangles}
For a triangle $\Delta$ with $\ell$ light vertices, and a set of triangles $T$, the paper defines
\[
 \wt(\Delta)=\begin{cases}1/(2\ell),&\ell>0\\0,&\ell=0\end{cases}
 \qquad \wt(T)=\sum_{\Delta\in T}\wt(\Delta)
\]
For a light vertex, $\wt(v)=\sum_{e\in\delta(v)}\wt(T_e)$. For a heavy vertex, $\wt(v)=0$. A triangle with $\ell>0$ light vertices occurs in exactly $2\ell$ light-vertex edge incidences. Its total contribution is therefore one. Consequently,
\[
 \sum_{v\in V}\wt(v)=t-|\{\Delta:\wt(\Delta)=0\}|
\]
This removes the contribution assigned to heavy vertices, but retains triangles that also have a light vertex. In the next section we show that the retained weight is a large fraction of $t$.

\subsubsection{Sampling edge incidences}
While we can sample vertices uniformly, we cannot do the same for edges. To do this, we sample $s_1$ vertices uniformly with replacement, forming a multiset $S$, and query their degrees. Define $d_S=\sum_{v\in S}d_v$, counting multiplicities. For $d_S>0$, we choose a positive-degree occurrence $v\in S$ with probability $d_v/d_S$, then a uniform incident edge on $v$. Each incidence has probability
\[
 \frac{d_v}{d_S}\frac1{d_v}=\frac1{d_S}
\]
This samples uniformly among incidences of $S$. \sourceResult{5}{Theorem 7} shows that the sampled vertex weight has an adequate lower tail.

\subsubsection{Estimating weights by neighbor sampling}
Once we have sampled an edge with the above procedure, we can sample its neighbors to estimate the triangle weight. Let $E_i$ denote the choice of vertex $v_i$, edge $e_i$, and lower-degree endpoint $u_i$ in iteration $i$. If $d_{u_i}\le\sqrt m$, take one neighbor sample $w_i$ with probability $d_{u_i}/\sqrt m$ and otherwise return zero. If a triangle is formed by $v_i, u_i, w_i$, calculate its weight $\wt(\Delta)$. If $v_i$ is light, $\Delta$ pays $\sqrt m\,\wt(\Delta)$ to the estimate $Y_i$. Hence, the conditional expectation for $Y_i$ from \sourceResult{6}{Claim 9} is
\[
 \E[Y_i\mid S,E_i]
 =\frac{d_{u_i}}{\sqrt m}\frac1{d_{u_i}}
   \ind_{\{v_i\in L\}}\sum_{\Delta\in T_{e_i}}\sqrt m\,\wt(\Delta)
 =\ind_{\{v_i\in L\}}\wt(T_{e_i})
\]
When $d_{u_i}>\sqrt m$, take $R=\lceil d_{u_i}/\sqrt m\rceil$ trials, each paying $d_{u_i}\wt(\Delta)$ for a retained triangle. Each has the same mean displayed above, so averaging preserves it. The low-degree sampling probability reduces the number of expensive classification calls, while the high-degree trials reduce variance.

\subsubsection{Constructing the final estimate}
For $d_S>0$, averaging over the selected incidence gives \sourceResult{6}{Claim 9}'s expectation identity:
\[
 \E[Y_i\mid S]
 =\sum_{\substack{v\in S\\d_v>0}}\frac{d_v}{d_S}\frac1{d_v}
       \ind_{\{v\in L\}}\sum_{e\in\delta(v)}\wt(T_e)
 =\frac1{d_S}\sum_{v\in S}\wt(v)
\]
The algorithm starts by sampling $s_1$ vertices to form $S$, then $s_2$ incidences of $S$. The final output $X$ can be expressed as
\[
  X=\frac{n\,d_S}{s_1s_2}\sum_{i=1}^{s_2}Y_i
\]
From the above identities, the conditional and unconditional expectations are
\[
 \E[X\mid S] = \frac{n\,d_S}{s_1s_2}\sum_{i=1}^{s_2}\E[Y_i\mid S] = \frac n{s_1}\sum_{v\in S}\wt(v)\qquad
 \E[X]=\sum_{v\in V}\wt(v)
\]
For fixed labels, the estimate is unbiased for the retained triangle weight. It need not be unbiased for $t$, because all-heavy triangles receive zero weight. There is no further division by three since the weight $1/(2\ell)$ already corrects repeated counting. Zero-degree vertices have weight zero. For $d_S=0$, return zero. The identities for $\E[X\mid S]$ and $\E[X]$ still hold, while ratios involving $d_S$ are not used.

\subsubsection{Complete algorithm}
\begin{algorithmbox}
\textbf{Procedure $\mathrm{heavy}(v)$ (\sourceResult{4}{Section 3})}
\begin{enumerate}
\setlength{\itemsep}{0pt}\setlength{\parskip}{0pt}
\item If $d_v>2m/(\varepsilon t)^{1/3}$, return \textbf{heavy}. For $d_v=0$, return \textbf{light}.
\item For $i=1,\ldots,c\log n$:
\begin{enumerate}
\setlength{\itemsep}{0pt}\setlength{\parskip}{0pt}
\item For $j=1,\ldots,s$:
  \begin{enumerate}
  \item Choose a uniform $e\in\delta(v)$ and its lower-degree endpoint $u$
  \item Sample $\lceil d_u/\sqrt m\rceil$ independent uniform neighbors. Set $Z_k=d_u$ when neighbor $k$ closes a triangle, and zero otherwise.
  \item Set $Y_j=\sum_kZ_k/\lceil d_u/\sqrt m\rceil$.
  \end{enumerate}
\item Set $X_i=d_v\sum_jY_j/s$.
\end{enumerate}
\item Return \textbf{heavy} if the median of the $X_i$ exceeds $t^{2/3}/\varepsilon^{1/3}$; otherwise return \textbf{light}.
\end{enumerate}
\end{algorithmbox}

\begin{algorithmbox}
\textbf{Procedure $\mathrm{estimate}$ (\sourceResult{6}{Section 4})}
\begin{enumerate}
\setlength{\itemsep}{0pt}\setlength{\parskip}{0pt}
\item Sample $s_1$ uniform vertices with replacement to obtain $S$. Query their degrees, set $d_S=\sum_{v\in S}d_v$, and set up degree-proportional sampling. If $d_S=0$, return zero.
\item For $i=1,\ldots,s_2$:
\begin{enumerate}
\setlength{\itemsep}{0pt}\setlength{\parskip}{0pt}
\item Choose $v\in S$ proportional to $d_v$, then uniform $e\in\delta(v)$. Let $u$ be the lower-degree endpoint.
\item If $d_u\le\sqrt m$, set $R=1$ with probability $d_u/\sqrt m$ and $R=0$ otherwise. If $d_u>\sqrt m$, set $R=\lceil d_u/\sqrt m\rceil$.
\item For $j=1,\ldots,R$, sample a uniform neighbor of $u$. If it closes no triangle, set $Z_j=0$. Otherwise call $\mathrm{heavy}$ on all three vertices of the triangle $\Delta$. Set $Z_j=0$ if $v$ is heavy; otherwise set $Z_j=\max(d_u,\sqrt m)\wt(\Delta)$.
\item Set $Y_i=\sum_jZ_j/R$ when $R>0$, and zero otherwise.
\end{enumerate}
\item Return $X=n(\sum_{v\in S}d_v)(\sum_iY_i)/(s_1s_2)$.
\end{enumerate}
\end{algorithmbox}

\subsubsection{Choosing thresholds and sample sizes}
The accuracy parameter is $\varepsilon$; \sourceResult{7}{Theorem 11} rescales it for the final guarantee. The paper leaves $c,c_1,c_2$ as sufficiently large absolute constants, without numerical values.

The degree cutoff $2m/(\varepsilon t)^{1/3}$ and triangle cutoff $t^{2/3}/\varepsilon^{1/3}$ identify vertices that could dominate a sample (\sourceResult{4}{Lemma 3}). The neighbor scale $\sqrt m$ balances conditional variance and sampling cost (\sourceResult{4}{Lemmas 2 and 5}).

Within each classifier repetition, use
\[
 s=\frac4{\varepsilon^2}\frac{m^{3/2}}t
\]
These incident-edge samples estimate $t_v$ (\sourceResult{4}{Lemma 2}). The median of $c\log n$ repetitions improves label reliability (\sourceResult{4}{Lemma 3}).

For the initial vertex sample, use
\[
 s_1=c_1\varepsilon^{-3}\log(n/\varepsilon)\frac n{t^{1/3}}
\]
This makes the sampled light-vertex weight representative of the graph (\sourceResult{5}{Theorem 7}).

For the main averaging stage, use
\[
 s_2=c_2\varepsilon^{-4}(\log n)^2\frac{m^{3/2}}t
\]
These iterations estimate the weight associated with $S$. \sourceResult{6}{Theorem 8} uses \sourceResult{6}{Claim 9} to bound underestimation. The next section discusses the qualifications in these source proofs.

\subsection{Concentration and Running time analysis}
We follow the source results in algorithmic order, using its events $E_j,E_i$ and estimator notation. Weight calculations fix labels satisfying \sourceResult{4}{Lemma 3}. Its claimed failure probability $1/n$ must be added when those labels are not conditioned on. Calculations invoking unproved source bounds remain conditional on those bounds.

\subsubsection{Variance of the vertex triangle estimator (\sourceResult{4}{Lemma 2})}
Fix iteration $j$ of $\mathrm{heavy}(v)$. Condition on the selected edge $e_j$ and lower-degree endpoint $u_j$, the event $E_j$. A neighbor closes a triangle with probability $t_{e_j}/d_{u_j}$, giving
\[
 \E[Z_k\mid E_j]=t_{e_j}\qquad
 \operatorname{var}(Z_k\mid E_j)
 \le\E[Z_k^2\mid E_j]
 =d_{u_j}\E[Z_k\mid E_j]
\]
By independence of the neighbor trials and linearity of expectation,
\[
 \E[Y_j\mid E_j]=t_{e_j}\qquad
 \boxed{\operatorname{var}(Y_j\mid E_j)
 \le\frac{d_{u_j}}{\lceil d_{u_j}/\sqrt m\rceil}\E[Y_j\mid E_j]
 \le\sqrt m\,\E[Y_j\mid E_j]}
\]
Averaging gives $\E[Y_j]=t_v/d_v$. However, total variance gives
\[
 \operatorname{var}(Y_j)
 =\E[\operatorname{var}(Y_j\mid E_j)]+\operatorname{var}(t_{e_j})
 \le\sqrt m\,\E[Y_j]+\operatorname{var}(t_{e_j})
\]
The paper asserts $\operatorname{var}(Y_j)\le\sqrt m\,\E[Y_j]$, omitting the last term. That assertion does not hold in general since more neighbor trials do not remove variation between selected edges. Let $Y=\sum_jY_j/s$. \emph{Assuming the source's stronger assertion}, its Chebyshev calculation is
\[
 \Pr\!\left[\left|Y-\frac{t_v}{d_v}\right|>\varepsilon\max\!\left(\frac{t_v}{d_v},\frac tm\right)\right]
 \le\frac{\sqrt m\,(t_v/d_v)}{s\varepsilon^2\max(t_v/d_v,t/m)^2}
 \le\frac{m^{3/2}}{s\varepsilon^2t}\le\frac14
\]
For the penultimate inequality, the algebra uses $\max(a,b)^2\ge ab$. The final inequality uses the sample size $s$ from the previous section.

Multiplying the deviation threshold by $d_v$, since $X_i=d_vY$, yields \sourceResult{4}{Lemma 2}'s stated bound
\[
 \boxed{\Pr\left[|X_i-t_v|>\varepsilon\max \left(t_v,\frac{td_v}{m}\right)\right]\le1/4}
\]
If $t_v=0$, the samples vanish, so no division by zero is needed. The above calculation is conditional on the source's stronger variance assertion, which is not justified by the author.

\subsubsection{Classification guarantees through median amplification (\sourceResult{4}{Lemma 3})}
Assume $d_v\le2m/(\varepsilon t)^{1/3}$, otherwise the degree test already returns heavy. Then $td_v/m\le2t^{2/3}/\varepsilon^{1/3}$. Assuming \sourceResult{4}{Lemma 2}, the proof considers two cases. If $t_v>2t^{2/3}/\varepsilon^{1/3}$, \sourceResult{4}{Lemma 2} makes a repetition vote heavy with probability at least $3/4$. If $t_v\le t^{2/3}/(2\varepsilon^{1/3})$, its error threshold is at most $\varepsilon(2t^{2/3}/\varepsilon^{1/3})$, so it votes light with probability at least $3/4$ for small $\varepsilon$.

Chernoff on $c\log n$ repetitions makes the median incorrect with probability at most $1/n^2$ per vertex. A union bound gives the source's simultaneous guarantee, with probability at least $1-1/n$.
\[
 \boxed{\begin{aligned}
 v\in L&\ \Longrightarrow\ t_v\le2t^{2/3}/\varepsilon^{1/3} \\
 v\in H&\ \Longrightarrow\ d_v>2m/(\varepsilon t)^{1/3}
               \ \text{or}\ t_v>t^{2/3}/(2\varepsilon^{1/3})
 \end{aligned}}
\]

\subsubsection{Bounding the loss from all-heavy triangles (\sourceResult{4}{Corollary 4}, \sourceResult{5}{Lemma 6})}
Corollary 4 states $|H|\le3(\varepsilon t)^{1/3}$, but the stated thresholds do not establish this numerical constant. The identities $\sum_vd_v=2m$ and $\sum_vt_v=6t$, divided by \sourceResult{4}{Lemma 3}'s respective degree and triangle cutoffs, give only
\[
 |H|\le(\varepsilon t)^{1/3}+12(\varepsilon t)^{1/3}=13(\varepsilon t)^{1/3}
\]
This justifies an $O(\varepsilon t)$ loss, but not the constants assumed in the paper.

\sourceResult{5}{Lemma 6} introduces $\chi(e,\Delta)$, the indicator that $e$ belongs to $\Delta$. A triangle with $\ell>0$ light vertices has $\sum_{v\in L}\sum_{e\in\delta(v)}\chi(e,\Delta)=2\ell=1/\wt(\Delta)$. Thus the source interchanges sums to obtain
\[
 \sum_v\wt(v)=\sum_\Delta\wt(\Delta)\sum_{v\in L}\sum_{e\in\delta(v)}\chi(e,\Delta)
 =t-|\{\Delta:\wt(\Delta)=0\}|
\]
By bounding the number of all-heavy triangles, we can obtain a lower bound on the retained weight. Assuming its Corollary 4, the paper uses $\binom{|H|}{3}\le\binom{3(\varepsilon t)^{1/3}}{3}\le 9\varepsilon t$ to state
\[
 \boxed{\sum_{v\in V}\wt(v)\in[t(1-9\varepsilon),t]}
\]
Based on the actual calculation for $|H|$ above, $\binom{|H|}{3}\le\binom{13(\varepsilon t)^{1/3}}{3}\le 370\varepsilon t$ for $t\ge3$. This gives a weaker bound. However since this is a constant factor, we can adjust $\varepsilon$ to absorb it. The next sections use the source's $9\varepsilon t$ bound.

\subsubsection{Concentration of sampled vertex weights (\sourceResult{5}{Theorem 7})}
Here the source uses $s$ for the vertex sample size, locally to this theorem, and $Y=\sum_{i\le s}\wt(v_i)/s$. Using \sourceResult{5}{Lemma 6}'s stated bound,
\[
 \E[Y]\in[t(1-9\varepsilon)/n,t/n] \qquad
 0\le\wt(v)\le\frac{2t^{2/3}}{\varepsilon^{1/3}}
\]
For $s\ge(c\log(n/\varepsilon)/\varepsilon^3)n/t^{1/3}$, its bounded-variable Chernoff calculation is
\[
 \Pr[Y<(1-\varepsilon)\E[Y]]
 <\exp\!\left(-\frac{\varepsilon^2s\E[Y]}{6t^{2/3}/\varepsilon^{1/3}}\right)
\]
\[
 \frac{\varepsilon^2s\E[Y]}{6t^{2/3}/\varepsilon^{1/3}}
 \ge\frac{c}{12\varepsilon^{2/3}}\log(n/\varepsilon)
\]
For sufficiently large $c$, the conclusion is
\[
 \boxed{\Pr[Y<t(1-10\varepsilon)/n]<\varepsilon^2/n}
\]
Here $(1-\varepsilon)\E[Y]\ge t(1-10\varepsilon)/n$, so the displayed event is covered by Chernoff. This calculation is conditional on the source's $9\varepsilon t$ weight bound.

\subsubsection{Variance of the weighted estimator (\sourceResult{6}{Claim 9})}
Condition first on $S$, then on the selected incidence $E_i$. Section 2.5 gave the source's expectation calculation in both degree cases. If $d_{u_i}\le\sqrt m$, the output is bounded by $\sqrt m$, so the proof uses
\[
 \operatorname{var}(Y_i\mid S,E_i)
 \le\sqrt m\,\E[Y_i\mid S,E_i]
\]
If $d_{u_i}>\sqrt m$, each trial instead satisfies
\[
 \E[Z_j\mid S,E_i]=\ind_{\{v_i\in L\}}\wt(T_{e_i}) \qquad
 \operatorname{var}(Z_j\mid S,E_i)
 \le d_{u_i}\E[Z_j\mid S,E_i]
\]
Averaging $R=\lceil d_{u_i}/\sqrt m\rceil$ independent trials gives the same conditional bound for $Y_i$. The mean identity from Section 2.6 is valid. Total variance, however, only gives
\[
 \operatorname{var}(Y_i\mid S)\le\sqrt m\,\E[Y_i\mid S]
 +\operatorname{var}\!\left(\ind_{\{v_i\in L\}}\wt(T_{e_i})\mid S\right)
\]
\sourceResult{6}{Claim 9} asserts $\operatorname{var}(Y_i\mid S)\le\sqrt m\,\E[Y_i\mid S]$. The omitted term cannot generally be dropped, even for labels satisfying \sourceResult{4}{Lemma 3}. Once again, the paper assumes a stronger variance bound than is justified by the preceding calculations. The following calculations require the stronger bound, so we proceed under that assumption. However, this is a gap in the proof that prevents certifying the final guarantee.

\subsubsection{Controlling underestimation (\sourceResult{6}{Theorem 8})}
The proof obtains $\E[X\mid S]=n\sum_{v\in S}\wt(v)/s_1$. Assuming \sourceResult{5}{Lemma 6}'s printed weight bound gives $\E[X]\in[t(1-9\varepsilon),t]$, rather than the $1-2\varepsilon$ printed in the theorem statement. This can be absorbed into $\varepsilon$ for the final guarantee.

We call $S$ \emph{good} when
\[
 \frac1{s_1}\sum_{v\in S}\wt(v)\ge\frac{t(1-10\varepsilon)}n
\]
We call $S$ \emph{great} if it is \emph{good} and $d_S\le s_1(2m/n)(\log n)/\varepsilon$. Using \sourceResult{5}{Theorem 7}, $\E[d_S]=s_1(2m/n)$, Markov, and a union bound gives
\[
 \Pr[S \emph{\text{ not great}}]\le\frac{\varepsilon^2}{n}
              +\frac{\varepsilon}{\log n}\le\frac{2\varepsilon}{\log n}
\]
For \emph{great} $S$ and $Y=\sum_iY_i/s_2$, the correctly normalized mean bound is
\[
 \E[Y\mid S]=\frac{\sum_{v\in S}\wt(v)}{d_S}
 \ge\frac{\varepsilon t(1-10\varepsilon)}{2m\log n}
 \ge\frac{\varepsilon t}{4m\log n}
\]
This corrects the formula mentioned in the paper. Assuming \sourceResult{6}{Claim 9}'s asserted variance bound, conditional independence and Chebyshev now give
\begin{align*}
 \Pr[|Y-\E[Y\mid S]|>\varepsilon\E[Y\mid S]\mid S]
 &\le\frac{\sqrt m}{s_2\varepsilon^2\E[Y\mid S]}\\
 &\le\frac{\varepsilon^2t}{c_2m(\log n)^2\E[Y\mid S]}
 \le\frac{4\varepsilon}{c_2\log n}\le\frac{\varepsilon}{\log n}
\end{align*}
for sufficiently large $c_2$. Scaling $Y$ to $X$ preserves relative error, and
$(1-\varepsilon)\E[X\mid S]\ge(1-\varepsilon)(1-10\varepsilon)t\ge(1-20\varepsilon)t$.
Combining sampling failure with failure of \emph{greatness} gives
\[
 \boxed{\Pr[X<t(1-20\varepsilon)]\le\frac{3\varepsilon}{\log n}}
\]
Following the paper's convention, adding the probability of classification failure for heavy vertices adds an additional $1/n$ to the bound.

\subsubsection{Controlling overestimation and combining guarantees (\sourceResult{7}{Theorem 11})}
For the upper bound, $X\ge0$ and $\E[X]\le t$ give Markov's bound
\[
 \Pr[X>(1+\varepsilon)t]\le\frac1{1+\varepsilon},\qquad
 \Pr[X\le(1+\varepsilon)t]\ge\frac{\varepsilon}{1+\varepsilon}>\frac\varepsilon2
\]
We run $\mathrm{estimate}$ independently $r=\lceil c\varepsilon^{-1}\log\log n\rceil$ times and take the minimum, denoted $X_{\min}$. All runs must overestimate for their minimum to do so. Thus, for sufficiently large $c$,
\[
 \boxed{\Pr[X_{\min}>(1+\varepsilon)t]
 \le(1+\varepsilon)^{-r}\le e^{-r\varepsilon/2}\le\frac1{\log^2n}}
\]
For the lower bound, one bad run can make the minimum too small. Assuming the prerequisites from the previous section, a union bound gives
\[
 \Pr[X_{\min}<(1-20\varepsilon)t]\le r(3\varepsilon/\log n+1/n)
\]
Since any one run can make the minimum too small, we must account for the chance of underestimation across all runs. The paper claims that using the given value of $r$ and adjusting $\varepsilon$, we can get the above probability below $1/\log n$. This is not justified by the preceding calculations, which give a bound of $O(\varepsilon\log\log n/\log n)$.

The algorithm uses $m$ and $t$ to choose the required constants in every run. In \sourceResult{7}{Theorem 11}, the paper first estimates $m$ using the average-degree algorithm of Goldreich--Ron~\cite{GR08}. The paper also gives an average-degree result in \sourceResult{8}{Theorem 13}. Since the average degree is $2m/n$, its estimate yields an estimate of $m$. The algorithm then searches over geometric guesses $n^3,n^3/2,n^3/4,\ldots$ for $t$, applying the repeated estimator at each guess.

Putting together the upper and lower bounds, the paper claims that we can obtain a $(1\pm\varepsilon)$ estimate of $t$ with probability greater than $5/6$. The lower bound proof is subject to the assumptions pointed out above, but the upper bound is valid.

\subsubsection{Expected running time (\sourceResult{7}{Theorems 10--11})}
The runtime analysis follows the stages of the algorithm, with $\Os$ suppressing factors polynomial in $\varepsilon^{-1}$ and $\log n$. First, estimating $m$ using the average-degree procedure of Goldreich--Ron~\cite{GR08}, also treated in \sourceResult{8}{Theorem 13}, costs $\Os(n/\sqrt m)$. Since $t\le m^{3/2}$, this is at most $\Os(n/t^{1/3})$.

The algorithm next forms $S$ by sampling $s_1$ vertices, querying their degrees, and setting up degree-proportional sampling. This costs $O(s_1)=\Os(n/t^{1/3})$.

Once $S$ is available, each main iteration selects an incident edge and samples neighbors. Excluding classification, this has constant expected cost. The argument in \sourceResult{4}{Lemma 5} requires at most one neighbor trial when $d_v\le\sqrt m$. Otherwise, averaging over a uniform incident edge gives
\[
 \frac1{d_v}\sum_{w\in\Gamma(v)}\left(1+\frac{\min(d_v,d_w)}{\sqrt m}\right)
 \le3+\frac{2\sqrt m}{d_v}<5
\]
This is related to the Chiba--Nishizeki degree-sum bound~\cite{CN85}. Thus the $s_2$ main iterations cost $O(s_2)=\Os(m^{3/2}/t)$ before calls to $\mathrm{heavy}$.

The remaining cost comes from classifying vertices of encountered triangles. Each call to $\mathrm{heavy}$ uses $s$ edge samples in each of $c\log n$ repetitions, so \sourceResult{4}{Lemma 5} gives $\Os(m^{3/2}/t)$ expected time per call. \sourceResult{7}{Theorem 10} claims $\Os(1)$ expected calls in total, giving the same total classification cost. Its justification averages at most $2t_e/\sqrt m$ triangle discoveries per selected edge. Uniform-edge averaging gives $6t/m^{3/2}$, rather than the printed $2t/m^{3/2}$. Applying this argument to the actual incidence sampler still needs justification.

Finally, \sourceResult{7}{Theorem 11} states that repetition and geometric search preserve the suppressed polynomial and logarithmic factors. Using its stated call-count and search analysis, the costs above combine to
\[
 \Os\!\left(\frac n{\sqrt m}+\frac n{t^{1/3}}+\frac{m^{3/2}}t\right)
 =\boxed{\displaystyle\Os\!\left(\frac n{t^{1/3}}+\frac{m^{3/2}}t\right)}
\]

\section{Recent advances and Future directions}

We analyse a few recent works on triangle counting through random
walks~\cite{BS20}, exploiting arboricity~\cite{BCM26}, and adapting to
unknown arboricity~\cite{ERV25} to identify current areas of research
and possible directions for future work.

\subsection{Triangle Counting through Random Walks}
In complex networks and network science, the whole graph is often not
known. Bera and Seshadhri~\cite{BS20} study triangle counting in the
random-walk access model, where even the numbers of vertices and edges
are unknown. We have access to an arbitrary seed vertex and discover
portions of the graph through random walks, or crawls, from this vertex.
This captures a more practical setting, but earlier sampling techniques
cannot be applied directly: uniform vertex and edge samples are not
available as primitives, and graph sizes needed for normalization are
unknown. Even approaches such as wedge sampling face these difficulties.

The authors propose TETRIS: order vertices by degree, take a long random
walk, and sample among the observed edges with probability proportional
to the smaller endpoint degree. Sampled neighbors are then checked for
triangles, while repeated edge observations are used to estimate $m$.
They prove that this simple sampling approach works, with sublinear query
complexity in suitable regimes depending on mixing time, degeneracy, and
triangle concentration. The analysis is intricate and nontrivial.
This setting offers opportunities to develop better algorithms under
random-walk access, particularly when mixing is slow.

\subsection{Adapting to Unknown Arboricity}
Eden, Rubinfeld, and Vasilyan~\cite{ERV25} study how to exploit low arboricity
without trusting a supplied bound. In the augmented query model, which
includes uniform random-edge queries, their algorithm tries candidate
arboricity bounds and checks conditions needed for reliable estimation.
It either reports bad advice or returns an estimate with a correctness
guarantee; acceptance need not certify the arboricity bound itself.
Searching over candidates gives a $(1\pm\varepsilon)$ approximation without
prior arboricity knowledge in time
$\Os(m\alpha(G)/t+m/t^{2/3})$.
The additional $m/t^{2/3}$ term captures an unavoidable cost in their
testable-advice framework. They also extend the approach to streaming.

\subsection{Arboricity Matters in Triangle Counting with
Random Edges}
Various papers published since Seshadhri's work~\cite{Ses15} have combined ideas from earlier results. One such paper, by Bishnu, Chanda, and Mishra~\cite{BCM26}, builds on the findings of Eden, Levi, and Ron~\cite{ELR15} and other works to improve the query complexity of approximate triangle counting using arboricity, and to establish a corresponding lower bound. The algorithm additionally allows queries for a uniformly random edge $e$, helping reduce the query complexity to $\widetilde{O}(m\alpha\log(1/\delta)/(\epsilon^3T))$, where $\alpha=a(G)$ is the arboricity of the graph. Here, $\widetilde{O}$ suppresses polylogarithmic factors while displaying the dependence on $\delta$ and $\epsilon$. The paper also proves a lower bound of $\widetilde{\Omega}(m\alpha\log(1/\delta)/(\epsilon^2T))$.

For the algorithm, the authors define a few properties. An edge is $\tau$-heavy if it belongs to more than $\tau$ triangles. A triangle is $\tau$-heavy if all three of its edges are $\tau$-heavy; otherwise, it is $\tau$-light. For a graph $G$, the number of $\tau$-heavy triangles is at most $3T\alpha/\tau$.

The final algorithm combines a procedure for identifying heavy edges, a geometric search over guesses for $T$, and a triangle-count estimator with inputs $\alpha$, $\epsilon$, and $m$. Compared with Seshadhri's algorithm~\cite{Ses15}, it uses the arboricity parameter $\alpha$ rather than substituting the worst-case $O(\sqrt m)$ bound associated with the Chiba--Nishizeki analysis~\cite{CN85}. This improves the complexity for graphs with lower arboricity. Random-edge queries also remove the $n/T^{1/3}$ term associated with the initial vertex-sampling stage in~\cite{Ses15}, reducing the complexity further. For constant arboricity and $T>0$, the graph-dependent factor becomes $m/T$, compared with $m^{3/2}/T$ in the earlier bound.

\medskip
Together, these works suggest studying how to combine restricted access,
adaptation to graph structure, and reliable checks on sampling assumptions.
For random-walk methods, a direction is to obtain useful guarantees under
weaker mixing assumptions, and to develop more theoretical understanding of graph properties in this model.

\section{Conclusion}
This survey traces the development of approximate triangle counting through sampling, sparsification, and streaming methods to sublinear algorithms in the query model. Our study of Seshadhri’s algorithm explains how sampling from lower-degree endpoints, heavy–light vertex classification, and triangle weights combine to control sampling cost and repeated counting. We also identify a few gaps in the stated concentration proofs. The recent work surveyed considers partially observed graphs and algorithms whose complexity depends on arboricity without requiring its value in advance. Together, these approaches illustrate how graph structure and access assumptions determine the efficiency of triangle estimation. Future directions include obtaining comparable guarantees under more restricted query access or less reliable sampling, while retaining the improvements available from graph structure.



\newpage
\begingroup\small
\begin{thebibliography}{TKMF09}
\setlength{\itemsep}{0pt}\setlength{\parskip}{2pt}
\setlength{\baselineskip}{10pt}

\bibitem[TKMF09]{TKMF09}
Charalampos E.~Tsourakakis, U~Kang, Gary L.~Miller, and Christos Faloutsos.
\newblock DOULION: Counting triangles in massive graphs with a coin.
\newblock In \emph{Proceedings of the 15th ACM SIGKDD International
Conference on Knowledge Discovery and Data Mining}, pages 837--846, 2009.
\newblock \href{https://doi.org/10.1145/1557019.1557111}{doi:10.1145/1557019.1557111}.

\bibitem[TKM11]{TKM11}
Charalampos E.~Tsourakakis, Mihail N.~Kolountzakis, and Gary L.~Miller.
\newblock Triangle sparsifiers.
\newblock \emph{Journal of Graph Algorithms and Applications},
15(6):703--726, 2011.
\newblock \href{https://doi.org/10.7155/jgaa.00245}{doi:10.7155/jgaa.00245}.

\bibitem[KMPT10]{KMPT10}
Mihail N.~Kolountzakis, Gary L.~Miller, Richard Peng, and
Charalampos E.~Tsourakakis.
\newblock Efficient triangle counting in large graphs via degree-based
vertex partitioning.
\newblock In \emph{Algorithms and Models for the Web-Graph (WAW)},
pages 15--24, 2010.
\newblock \href{https://arxiv.org/abs/1011.0468}{arXiv:1011.0468}.

\bibitem[BFL+06]{BFL06}
Luciana S.~Buriol, Gereon Frahling, Stefano Leonardi,
Alberto Marchetti-Spaccamela, and Christian Sohler.
\newblock Counting triangles in data streams.
\newblock In \emph{Proceedings of the 25th ACM Symposium on Principles
of Database Systems}, pages 253--262, 2006.

\bibitem[AYZ97]{AYZ97}
Noga Alon, Raphael Yuster, and Uri Zwick.
\newblock Finding and counting given length cycles.
\newblock \emph{Algorithmica}, 17(3):209--223, 1997.

\bibitem[KV00]{KV00}
Jeong Han Kim and Van H.~Vu.
\newblock Concentration of multivariate polynomials and its applications.
\newblock \emph{Combinatorica}, 20(3):417--434, 2000.
\newblock \href{https://doi.org/10.1007/s004930070014}{doi:10.1007/s004930070014}.

\bibitem[Ses15]{Ses15}
C.~Seshadhri.
\newblock \emph{A Simpler Sublinear Algorithm for Approximating the Triangle
Count}.
\newblock arXiv preprint, 2015.
\newblock \href{https://arxiv.org/abs/1505.01927}{arXiv:1505.01927}.

\bibitem[ELR15]{ELR15}
Talya Eden, Amit Levi, and Dana Ron.
\newblock \emph{Approximately Counting Triangles in Sublinear Time}.
\newblock Electronic Colloquium on Computational Complexity,
Technical Report TR15-046, 2015.

\bibitem[CN85]{CN85}
Norishige Chiba and Takao Nishizeki.
\newblock Arboricity and subgraph listing algorithms.
\newblock \emph{SIAM Journal on Computing}, 14(1):210--223, 1985.

\bibitem[GR08]{GR08}
Oded Goldreich and Dana Ron.
\newblock Approximating average parameters of graphs.
\newblock \emph{Random Structures \& Algorithms}, 32(4):473--493, 2008.

\bibitem[SPK13]{SPK13}
C. Seshadhri, Ali Pinar, and Tamara G. Kolda.
\newblock Triadic measures on graphs: The power of wedge sampling.
\newblock In \emph{Proceedings of the 2013 SIAM International Conference on Data Mining (SDM)}, pages 10--18, 2013.

\bibitem[PTTW13]{PTTW13}
Aduri Pavan, Kanat Tangwongsan, Srikanta Tirthapura, and Kun-Lung Wu.
\newblock Counting and sampling triangles from a graph stream.
\newblock \emph{Proceedings of the VLDB Endowment}, 6(14):1870--1881, 2013.

\bibitem[JSP13]{JSP13}
Madhav Jha, C. Seshadhri, and Ali Pinar.
\newblock A space efficient streaming algorithm for triangle counting using the birthday paradox.
\newblock In \emph{Proceedings of the 19th ACM SIGKDD International
Conference on Knowledge Discovery and Data Mining}, pages 589--597, 2013.
\newblock \href{https://doi.org/10.1145/2487575.2487678}{doi:10.1145/2487575.2487678}.


\bibitem[BCM26]{BCM26}
A.~Bishnu, D.~Chanda, and G.~Mishra.
\newblock \emph{Arboricity Matters in Triangle Counting with Random Edges}.
\newblock In \emph{APPROX/RANDOM 2026}, LIPIcs, volume 392,
Article 55, 2026.


\bibitem[BS20]{BS20}
Suman K.~Bera and C.~Seshadhri.
\newblock How to count triangles, without seeing the whole graph.
\newblock In \emph{Proceedings of the 26th ACM SIGKDD International
Conference on Knowledge Discovery and Data Mining}, 2020.
\newblock \href{https://doi.org/10.1145/3394486.3403073}{doi:10.1145/3394486.3403073}.

\bibitem[ERV25]{ERV25}
Talya Eden, Ronitt Rubinfeld, and Arsen Vasilyan.
\newblock Testable algorithms for approximately counting edges and
triangles in sublinear time and space.
\newblock arXiv preprint, 2025.
\newblock \href{https://arxiv.org/abs/2509.20351}{arXiv:2509.20351}.

\bibitem[SW05]{SW05}
Thomas Schank and Dorothea Wagner.
\newblock Finding, counting and listing all triangles in large graphs,
an experimental study.
\newblock In \emph{Experimental and Efficient Algorithms (WEA)},
pages 606--609, 2005.

\bibitem[Tso08]{Tso08}
Charalampos E.~Tsourakakis.
\newblock Fast counting of triangles in large real networks without counting:
Algorithms and laws.
\newblock In \emph{Proceedings of the IEEE International Conference on
Data Mining (ICDM)}, pages 608--617, 2008.

\end{thebibliography}
\endgroup
\end{document}